\documentclass[aps,prd,reprint,superscriptaddress]{revtex4-2}

\usepackage{graphicx}
\usepackage{dcolumn}
\usepackage{bm}
\usepackage{amsmath}
\usepackage{amssymb}
\usepackage{microtype}
\usepackage{float}
\usepackage{multirow}
\usepackage{mathrsfs}
\usepackage{xcolor}
\usepackage{comment}
\usepackage{booktabs}
\usepackage{mathtools}
\usepackage{anyfontsize}
\usepackage{textcomp}
\usepackage[caption=false]{subfig}
\usepackage{hyperref}
\usepackage[nameinlink,noabbrev]{cleveref}
\hypersetup{
    colorlinks = true,
    citecolor  = red,    
    linkcolor  = blue,   
    urlcolor   = blue    
}

\DeclareUnicodeCharacter{2212}{\textminus}

\begin{document}
\title{Spin-2 Portal Dark Matter in Warm Inflation}

\author{Phongsakorn Sereewat}
\email{phongsakorn.ser@student.mahidol.edu}
\affiliation{Department of Physics, Faculty of Science, Mahidol University, 272 Rama VI Road, Ratchathewi, Bangkok 10400, Thailand}

\begin{abstract}
We investigate gravitational freeze-in production of scalar dark matter (DM)
through the graviton and a massive spin-2 mediator in a warm inflation (WI)
background, where a thermal bath at nearly constant temperature $T_e$ is
sustained during inflation. The mediator couples to the Standard Model and to the
DM with strengths $g_{\rm SM}=g\cos\theta$ and $g_{\rm DM}=g\sin\theta$, so the
model is parametrized by the mixing angle $\theta$, with $\theta=0$ recovering
the graviton portal. We compute the production rate analytically and numerically
in the light, resonant and heavy regimes of the mediator mass $m_{\tilde h}$. The
relic abundance is largest near the resonance, $m_{\tilde h}\simeq1.4\,T_e$, where the mediator is
produced on-shell, and it can exceed the graviton-portal
contribution by up to $\sim10^{15}$. Compared with cold inflation (CI) with
perturbative reheating, WI increases the yield by up to $\sim10^{10}$ for heavy
mediators. Even against CI with instantaneous reheating at $T_e$, WI gives up to
$\sim10^{3}$ times more DM for $m_{\tilde h}\sim30\,T_e$, although slightly less
for $m_{\tilde h}\sim T_e$. We then determine the region of
the $(m_X,m_{\tilde h},\theta)$ parameter space that reproduces the observed
abundance, $\Omega_X h^2=0.12$, and show how it differs between WI and CI.
\end{abstract}
\maketitle

\section{Introduction}
Cosmic inflation~\cite{PhysRevD.23.347}, a phase of accelerated expansion in the early Universe, explains the observed homogeneity and isotropy of the cosmos. How the inflaton is connected to the Standard Model (SM), however, is still unknown. In the standard picture the inflaton oscillates about the minimum of its potential once inflation ends and decays into SM particles, which thermalize into the radiation bath; we call this cold inflation (CI). Refs.~\cite{Bastero_Gil_2016, Berghaus_2025} showed, within a consistent effective field theory, that a thermal bath can instead be maintained during inflation itself. The inflaton then dissipates energy into radiation continuously, and the Universe passes smoothly into radiation domination without a separate reheating stage. This scenario is warm inflation (WI); see Ref.~\cite{Berera_2009} for a review.

Since a hot SM bath is present throughout WI, dark matter (DM) can be produced by scatterings of SM particles in this bath. The same process occurs in CI, but only once the bath has formed during reheating, so the production can be more efficient in WI. Scalar DM produced this way was studied in Ref.~\cite{Wang_2025}, and Proca DM in Ref.~\cite{sereewat2026gravitationalproductionnonminimallycoupled}.

Here we focus on DM that interacts with the SM only through spin-2 exchange. Even if DM has no other coupling, gravity alone allows $\mathrm{SM\,SM}\to\mathrm{XX}$ through graviton exchange, and the resulting freeze-in abundance has been studied in Refs.~\cite{Garny2016, Tang2017, Garny2018}. Extra-dimensional and related constructions also contain massive spin-2 states~\cite{Giudice1999, Lee2014, Geng2013}, which can act as an additional portal with a coupling set by an intermediate scale $\Lambda\lesssim M_P$ rather than by the Planck scale. Ref.~\cite{Bernal_2018} computed DM production through a massive and a massless spin-2 mediator during reheating in cold inflation. To our knowledge the same portal has not been studied in warm inflation. The thermal bath is hotter in WI than in CI for the same end-of-inflation conditions, so a heavy mediator can be produced more efficiently, which we quantify below.

A massive spin-2 field requires care, because the nonlinear completion of Fierz--Pauli theory~\cite{FierzPauli1939} generally propagates an extra degree of freedom, the Boulware--Deser ghost~\cite{BoulwareDeser1972}. Ghost-free nonlinear constructions exist~\cite{deRham2011, HassanRosen2012, Nibbelink2005, Nibbelink2007}; see Refs.~\cite{Hinterbichler2012,deRham2014} for reviews. Since we do not need the self-interactions of the mediator, we use the linear Fierz--Pauli Lagrangian and assume that it can be embedded in such a completion. In this theory the massive spin-2 has five polarizations, as expected.

Finally, there are two standard ways to produce DM thermally. In freeze-out~\cite{LeeWeinberg1977, KolbTurner1990}, DM is in thermal equilibrium with the SM at early times and decouples as the Universe expands. In freeze-in~\cite{Hall2010, Bernal2017review}, DM never reaches equilibrium: it is produced slowly from the SM bath, and the inverse process can be neglected because its density stays far below the equilibrium value. We work in the freeze-in regime.

The rest of this paper is organized as follows. In Sec.~\ref{sec:model} we introduce the model, in which the SM and DM couple to a massless graviton and a massive spin-2 mediator, and review the warm-inflation background (Sec.~\ref{sec:WI}). In Sec.~\ref{sec:production} we compute the production rate of SM\,SM$\to$XX and the resulting DM yield. In Sec.~\ref{sec:relic_freezein} we obtain the relic abundance analytically in each mediator-mass regime and compare it with numerical results, study how the contribution of the massive spin-2 depends on the coupling angle $\theta$, compare warm and cold inflation, and determine the parameters $(m_{\tilde h},m_X,\theta)$ that reproduce the observed abundance. We conclude in Sec.~\ref{sec:conclusion}. Appendix~\ref{app:boltzmann} derives the Boltzmann equation and the production rate, and Appendix~\ref{app:amplitudes} collects the decay widths, squared amplitudes and analytic production rates.

\section{The Model}
\label{sec:model}

We take a minimal extension of the SM in a WI background~\cite{Berera_2009}. Besides the massless
graviton $h_{\mu\nu}$, the field content is a DM candidate $X$
and a massive spin-2 mediator $\tilde h_{\mu\nu}$~\cite{Han1999}. The full Lagrangian is
\begin{equation}
  \mathcal{L} = \mathcal{L}_{\rm WI}+\mathcal{L}_{\rm SM} + \mathcal{L}_{\rm DM}
              + \mathcal{L}_{\rm EH} + \mathcal{L}_{\tilde h}
              + \mathcal{L}^{1}_{\rm int} + \mathcal{L}^{2}_{\rm int} ,
  \label{eq:L}
\end{equation}
where $\mathcal{L}_{\rm SM}$ and $\mathcal{L}_{\rm DM}$ are the SM and DM
Lagrangians. $\mathcal{L}_{\rm EH}$ is the Einstein--Hilbert term, which gives
the graviton kinetic term once the metric is expanded about flat space,
$g_{\mu\nu}\simeq\eta_{\mu\nu}+h_{\mu\nu}/M_P$. $\mathcal{L}_{\tilde h}$ is
the ghost-free Fierz--Pauli Lagrangian~\cite{FierzPauli1939,Hinterbichler2012,deRham2014}, containing the kinetic and mass terms
of the massive spin-2 field, and $\mathcal{L}_{\rm WI}$ is the warm-inflation
Lagrangian~\cite{Ramos:2013nsa,Bartrum:2013fia}.

For $\mathcal{L}_{\rm WI}$ we adopt the warm little inflaton
scenario~\cite{Bastero_Gil_2016}, in which the inflaton $\phi$ is a pseudo-Goldstone
boson, so that its potential is protected from large thermal corrections. The inflaton
couples to heavy fields that decay into SM particles, so it continuously transfers
energy to the SM bath and keeps it thermalized throughout inflation. At the
macroscopic level, this interaction is described by the dissipation coefficient
$\Upsilon \propto\,T$, and the resulting background is briefly reviewed in
Sec.~\ref{sec:WI}.

The last two terms describe how the massless graviton ($i=1$) and the massive
mediator ($i=2$) couple to matter. By the equivalence principle~\cite{Weinberg1964}, both couple
to the energy--momentum tensors~\cite{Giudice1999,Han1999}:
\begin{align}
  \mathcal{L}^{1}_{\rm int} &= \frac{1}{2M_P}\, h_{\mu\nu}
      \left(T^{\mu\nu}_{\rm SM} + T^{\mu\nu}_{X}\right), \label{eq:L1}\\
  \mathcal{L}^{2}_{\rm int} &= \frac{1}{\Lambda}\, \tilde h_{\mu\nu}
      \left(g_{\rm SM}\, T^{\mu\nu}_{\rm SM} + g_{\rm DM}\, T^{\mu\nu}_{X}\right).
  \label{eq:L2}
\end{align}
Here $M_P \simeq 2.4\times10^{18}~\mathrm{GeV}$ is the reduced Planck mass.
The scale $\Lambda \lesssim M_P$ is an intermediate scale that sets the
strength of the new spin-2 interaction. The dimensionless couplings $g_{\rm SM}$
and $g_{\rm DM}$ allow the mediator to couple differently to the visible and
dark sectors. Only two of the three parameters $(\Lambda, g_{\rm SM}, g_{\rm DM})$
are independent: the $\tilde h$ contribution is invariant under
$\Lambda\to c\Lambda$, $g_{\rm SM}\to c\,g_{\rm SM}$, $g_{\rm DM}\to c\,g_{\rm DM}$,
and the graviton contribution does not depend on them at all.

The scale $\Lambda$ is also the cutoff of the effective description, so we require
$\sqrt s\ll\Lambda$ and $m_{\tilde h}<\Lambda$. Unless stated otherwise, we fix
$\Lambda=10^{16}$~GeV. This is far above the bath temperature
$T_e\simeq2.2\times10^{13}$~GeV, with $T_e/\Lambda\simeq2\times10^{-3}$, and the collisions
that dominate production have $\sqrt s\sim10\,T_e\simeq0.02\,\Lambda$, so the effective theory
holds.

The energy--momentum tensor depends on the spin $a$ of the field. For a real
scalar, a Dirac fermion and a vector, respectively,
\begin{equation}
\begin{aligned}
  T^{0}_{\mu\nu}
    &= \frac{1}{2}\Bigl(\partial_{\mu}\phi\,\partial_{\nu}\phi
       + \partial_{\nu}\phi\,\partial_{\mu}\phi
       - \eta_{\mu\nu}\,\partial_{\alpha}\phi\,\partial^{\alpha}\phi\Bigr),\\[6pt]
  T^{1/2}_{\mu\nu}
    &= \frac{i}{4}\,\bar\psi\bigl(\gamma_{\mu}\partial_{\nu}
       + \gamma_{\nu}\partial_{\mu}\bigr)\psi
       - \frac{i}{4}\bigl(\partial_{\mu}\bar\psi\,\gamma_{\nu}
       + \partial_{\nu}\bar\psi\,\gamma_{\mu}\bigr)\psi,\\[6pt]
  T^{1}_{\mu\nu}
    &= \frac{1}{2}\Bigl(F_{\alpha\mu}F_{\nu}{}^{\alpha}
       + F_{\alpha\nu}F_{\mu}{}^{\alpha}
       + \frac{1}{2}\,\eta_{\mu\nu}F_{\alpha\beta}F^{\alpha\beta}\Bigr).
\end{aligned}
\label{eq:T}
\end{equation}

\begin{figure}
    \centering
    \includegraphics[width=0.85\linewidth]{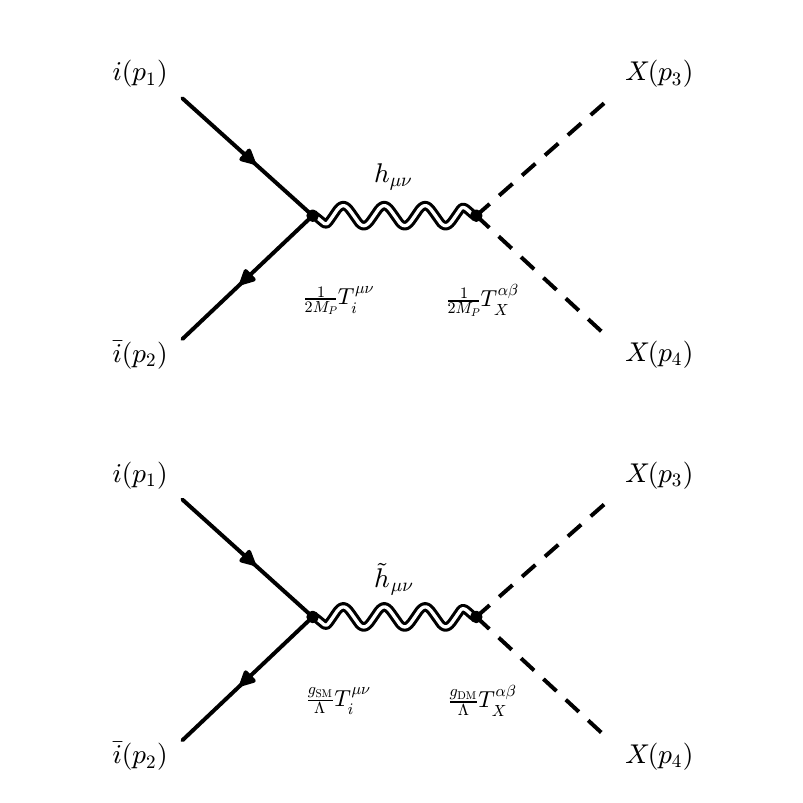}
    \caption{Feynman diagram of the process $\mathrm{SM\,SM}\to XX$.}
    \label{fig:feyn}
\end{figure}

The amplitude for $\mathrm{SM}^a(p_1)+\mathrm{SM}^a(p_2)\to
\mathrm{DM}^b(p_3)+\mathrm{DM}^b(p_4)$ is obtained by sandwiching the
interaction Lagrangians between the initial and final states. It factorizes
into two partial amplitudes joined by the propagator of the exchanged spin-2
state:
\begin{equation}
  \mathcal{M}^{ab} \propto \sum_{i=1,2}
     \langle p_1^a p_2^a|\mathcal{L}^{i}_{\rm int}|p_3^b p_4^b\rangle
  \propto \sum_{i=1,2}
     \mathcal{M}^{a}_{\mu\nu}\,\Pi_i^{\mu\nu\rho\sigma}\,\mathcal{M}^{b}_{\rho\sigma}.
  \label{eq:Mab}
\end{equation}
Here $b$ labels the DM spin, and $\Pi_1$ and $\Pi_2$ are the graviton and
massive spin-2 propagators, as shown in Fig.~\ref{fig:feyn}.

The massless graviton propagator in the Lorentz gauge is~\cite{Giudice1999,Lee2014}
\begin{equation}
  \Pi^{h}_{\mu\nu,\alpha\beta}(k)=
  \frac{i\Big[\tfrac12\big(\eta_{\alpha\nu}\eta_{\beta\mu}+\eta_{\alpha\mu}\eta_{\beta\nu}\big)
        -\tfrac12\,\eta_{\alpha\beta}\eta_{\mu\nu}\Big]}{k^{2}} ,
\end{equation}
and that of the massive spin-2 state is
\begin{equation}
  \Pi^{\tilde h}_{\mu\nu,\alpha\beta}(k)=
  \frac{i\,P_{\mu\nu,\alpha\beta}}{k^{2}-m_{\tilde h}^{2}+i\,m_{\tilde h}\Gamma_{\tilde h}} .
\end{equation}
The sum over the five polarizations of the massive state is
\begin{align}
  P_{\mu\nu,\alpha\beta}&=\sum_{\lambda=1}^{5}\varepsilon_{\mu\nu}(k,\lambda)\,\varepsilon^{*}_{\alpha\beta}(k,\lambda)
  , \\
    P_{\mu\nu,\alpha\beta} &=\tfrac12\big(G_{\mu\alpha}G_{\nu\beta}+G_{\nu\alpha}G_{\mu\beta}\big)
  -\tfrac13\,G_{\mu\nu}G_{\alpha\beta},\\
  G_{\mu\nu}&\equiv\eta_{\mu\nu}-\frac{k_\mu k_\nu}{m_{\tilde h}^{2}} .
\end{align}
Since the SM and DM stress tensors are conserved, the $k_\mu k_\nu$ terms drop out of the amplitudes. 

The
SM-side partial amplitudes for $a=0,\,1/2,\,1$ are
\begin{equation}
\begin{aligned}
  \mathcal{M}^{0}_{\mu\nu}
    &= \frac{1}{2}\Bigl(p_{1\mu}p_{2\nu} + p_{1\nu}p_{2\mu}
       - \eta_{\mu\nu}\,p_1\!\cdot\! p_2\Bigr),\\[8pt]
  \mathcal{M}^{1/2}_{\mu\nu}
    &= \frac{1}{4}\,\bar v(p_2)
       \Bigl[\gamma_{\mu}(p_1-p_2)_{\nu}
       + \gamma_{\nu}(p_1-p_2)_{\mu}\Bigr]u(p_1),\\[8pt]
  \mathcal{M}^{1}_{\mu\nu}
    &= \frac{1}{2}\Bigl[\,
       \epsilon_2^{*}\!\cdot\!\epsilon_1\,(p_{1\mu}p_{2\nu}+p_{1\nu}p_{2\mu})\\
    &\quad - \epsilon_2^{*}\!\cdot\! p_1\,(p_{2\mu}\epsilon_{1\nu}+\epsilon_{1\mu}p_{2\nu})\\
    &\quad - \epsilon_1\!\cdot\! p_2\,(p_{1\nu}\epsilon^{*}_{2\mu}+p_{1\mu}\epsilon^{*}_{2\nu})\\
    &\quad + p_1\!\cdot\! p_2\,(\epsilon_{1\mu}\epsilon^{*}_{2\nu}+\epsilon_{1\nu}\epsilon^{*}_{2\mu})\\
    &\quad + \eta_{\mu\nu}\bigl(\epsilon_2^{*}\!\cdot\! p_1\,\epsilon_1\!\cdot\! p_2
       - p_1\!\cdot\! p_2\,\epsilon_2^{*}\!\cdot\!\epsilon_1\bigr)\Bigr].
\end{aligned}
\label{eq:Mpartial}
\end{equation}
The DM-side amplitudes have the same form with $p_1,p_2$ replaced by
$p_3,p_4$.

The amplitude is computed for each SM species $i$ (real scalar, Weyl fermion, gauge boson, with spin
$a=0,\tfrac12,1$) and for each DM spin $b$ (real scalar, Dirac fermion or vector). We define the
angle-integrated squared amplitude, summed over the polarizations of both the initial and final states,
\begin{equation}
  \mathcal{A}^{(i)} \equiv \int_{-1}^{1}\mathrm{d}\cos\theta
    \sum_{\rm pol}\left|\mathcal{M}^{ab}\right|^2 .
  \label{eq:Adef}
\end{equation}
The total rate is then obtained by summing over the SM species with the weights $N_i=4,\,45,\,12$ (four real scalars,
45 Weyl fermions and 12 gauge bosons), as in Eq.~\eqref{eq:rate_sigma} below.
The amplitude receives contributions from the massless graviton and the massive
spin-2 mediator, $\mathcal{A}^{(i)}=\mathcal{A}^{(i)}_{h}+\mathcal{A}^{(i)}_{\tilde h}$.
In the massless limit, where the amplitudes depend only on $s$ and
$t=-\tfrac{s}{2}(1-\cos\theta)$, the angular integral can be done analytically:
\begin{align}
  \mathcal{A}^{(i)}_{h} &= a_i\,\frac{s^2}{M_P^4}, \label{eq:A_h}\\
  \mathcal{A}^{(i)}_{\tilde h} &= c_i\,
    \frac{g_{\rm SM}^2\,g_{\rm DM}^2\,s^4}
         {\Lambda^4\big[(s-m_{\tilde h}^2)^2+m_{\tilde h}^2\Gamma_{\tilde h}^2\big]},
    \label{eq:A_htilde}
\end{align}
with the coefficients $a_i$ and $c_i$ (which depend on the DM spin $b$) given in Table~\ref{tab:A_SM}.
\begin{table}[b]
\caption{\label{tab:A_SM}Coefficients $a_i$ and $c_i$ of Eqs.~\eqref{eq:A_h} and \eqref{eq:A_htilde} for each
SM species $i$ (real scalar, Weyl fermion, gauge boson) and each DM spin. The total rate uses the weighted sums
$\bar a=\sum_iN_iS_i\,a_i$ and $\bar c=\sum_iN_iS_i\,c_i$ with $(N_i,S_i)=(4,\tfrac12),(45,1),(12,\tfrac12)$;
for scalar DM, $\bar a=73/480$ and $\bar c=209/90$.}
\begin{ruledtabular}
\begin{tabular}{cccccccc}
 & \multicolumn{3}{c}{$a_i$} & & \multicolumn{3}{c}{$c_i$} \\
SM species $i$ & Scalar & Fermion & Vector & & Scalar & Fermion & Vector \\
\hline
scalar $(0)$        & $1/240$ & $1/480$  & $1/80$    & & $1/90$ & $1/30$ & $13/90$ \\
fermion $(1/2)$     & $1/480$ & $1/160$  & $13/480$  & & $1/30$ & $1/10$ & $13/30$ \\
vector $(1)$        & $1/120$ & $1/40$   & $13/120$  & & $2/15$ & $2/5$  & $26/15$ \\
\end{tabular}
\end{ruledtabular}
\end{table}
The corresponding cross section is
\begin{equation}
  \sigma^{(i)}_{\rm SM \to DM} = \frac{\mathcal{A}^{(i)}}{64\pi s\,g_i^2}\,
  \sqrt{\frac{s-4m_X^2}{s-4m_i^2}},
  \label{eq:sigma}
\end{equation}
where a symmetry factor $1/2$ for the identical final-state particles is included, and $g_i$ is the
number of internal degrees of freedom of each initial particle: $g_\varphi=1$, $g_\psi=2$,
$g_A=3$, and $g_\gamma=2$.

\subsection{Warm Inflation Background}
\label{sec:WI}

In WI, the inflaton keeps transferring energy to a radiation
bath while inflation is still taking place. The background is therefore
determined by both components together, whose energy densities obey
\begin{equation}
\begin{aligned}
    \dot{\rho}_\phi + 3H(\rho_\phi + p_\phi) &= -\Upsilon(\phi,T)\,(\rho_\phi + p_\phi),\\
    \dot{\rho}_r + 3H(\rho_r + p_r) &= +\Upsilon(\phi,T)\,(\rho_\phi + p_\phi).
\end{aligned}
\label{eq:cont}
\end{equation}
Here the subscripts $\phi$ and $r$ refer to the inflaton and the radiation, and
$\Upsilon$, which has mass dimension one, is the dissipation coefficient that
controls how fast energy flows from the former to the latter. For a spatially
homogeneous inflaton field,
\begin{equation}
    \rho_\phi = \frac{1}{2}\dot{\phi}^2 + V(\phi), \qquad
    p_\phi = \frac{1}{2}\dot{\phi}^2 - V(\phi),
    \label{eq:rho_p}
\end{equation}
which gives $\rho_\phi + p_\phi = \dot{\phi}^2$. Inserting Eq.~\eqref{eq:rho_p}
into Eq.~\eqref{eq:cont} and taking $p_r = \rho_r/3$ for the radiation yields
\begin{equation}
\begin{aligned}
    \ddot{\phi} + (3H + \Upsilon)\dot{\phi} + V'(\phi) &= 0,\\
    \dot{\rho}_r + 4H\rho_r &= \Upsilon\dot{\phi}^2.
\end{aligned}
\label{eq:eom}
\end{equation}
These are closed by the Friedmann equation,
\begin{equation}
    H^2 = \frac{\rho_\phi + \rho_r}{3M_P^2},
    \label{eq:friedmann}
\end{equation}
with $M_P$ the reduced Planck mass, and together they fix the background
evolution. We also assume throughout that the DM energy density
is negligible, $\rho_X \ll \rho_r+\rho_\phi$, so its effect on the background
can be ignored.

A convenient quantity is the dissipation ratio $Q \equiv \Upsilon/(3H)$, which
compares dissipation with Hubble friction. The cases $Q<1$ and $Q>1$ are the
weak and strong dissipative regimes. During slow roll the radiation produced
is balanced by its dilution, so $\dot{\rho}_r \simeq 0$ and
\begin{equation}
    \rho_r \simeq \frac{\Upsilon\dot{\phi}^2}{4H} = \frac{3}{4}\,Q\,\dot{\phi}^2 .
    \label{eq:rho_r_sr}
\end{equation}

The bath temperature follows from the radiation density~\cite{KolbTurner1990},
\begin{equation}
    T = \left(\frac{30\,\rho_r}{\pi^2 g_*}\right)^{1/4},
    \label{eq:Tbath}
\end{equation}
where $g_*$ counts the relativistic degrees of freedom. Above the electroweak
scale the SM has $g_* = 106.75$, and this rises to
$g_* = 107.75$ if the inflaton quanta are thermalized as well, adding one
bosonic degree of freedom. For the warm regime to be self-consistent we need
$T > H$, so that thermal fluctuations dominate over the de Sitter vacuum
ones.

Computing $\Upsilon(\phi,T)$ from first principles needs thermal field theory.
Earlier work showed that a linear dissipation coefficient $\Upsilon=C_T\,T$
combined with a quartic potential $V(\phi)=\lambda\phi^4$ gives a viable warm
inflation~\cite{Bastero_Gil_2016, Berghaus_2025}. We adopt this setup in what
follows, and expect our main qualitative conclusions to carry over to other
models where dissipation maintains $T\gg H$.

In warm inflation the curvature perturbation has two sources: the quantum
fluctuations of the inflaton and the thermal noise of the bath. If the inflaton
fluctuations are thermalized, the scalar power spectrum at horizon crossing
is~\cite{Bartrum:2013fia,Ramos:2013nsa}
\begin{equation}
\Delta_\mathcal{R}^2=\left(\frac{H^2}{2\pi\dot\phi}\right)^2
\left[1+2n_{\rm BE}+\frac{2\sqrt3\,\pi Q}{\sqrt{3+4\pi Q}}\,\frac{T}{H}\right]G(Q),
\label{eq:DeltaR}
\end{equation}
with $n_{\rm BE}=(e^{H/T}-1)^{-1}$ the Bose--Einstein occupation number of the
inflaton modes and $Q=\Upsilon/3H$. In the bracket, the first term is the
vacuum (cold inflation) contribution, the second is its thermal enhancement,
and the third comes from the noise accompanying dissipation. The factor $G(Q)$
encodes the growth of inflaton perturbations through their coupling to
radiation fluctuations when $\Upsilon$ depends on temperature~\cite{Graham:2009bf}.
For $\Upsilon\propto T$ we use the numerical fit
$G(Q)=1+0.335\,Q^{1.364}+0.0185\,Q^{2.315}$~\cite{Benetti:2016jhf}. The spectral
index and the tensor-to-scalar ratio are then
\begin{equation}
n_s-1=\frac{\mathrm{d}\ln\Delta_\mathcal{R}^2}{\mathrm{d}\ln k},\qquad
r=\frac{2H^2}{\pi^2M_P^2\,\Delta_\mathcal{R}^2}.
\end{equation}
We evaluate them at the pivot scale, which exits the horizon 60 e-folds before
inflation ends, and label each model by $Q_0$, the value of $Q$ two e-folds
before the pivot.

\begin{figure}
  \includegraphics[width=0.85\columnwidth]{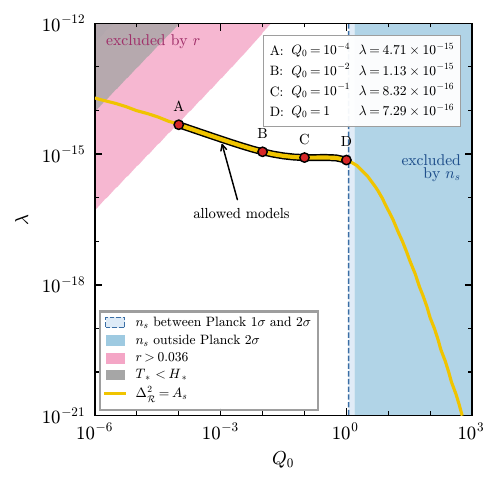}
  \caption{CMB constraints on warm inflation with $V=\lambda\phi^4$ and
  $\Upsilon=C_T T$. Physical models lie along the yellow line
  $\Delta_\mathcal{R}^2=A_s$. The shaded regions are excluded by $n_s$
  (Planck $2\sigma$), by $r>0.036$, and by $T_*<H_*$. The outlined segment is
  allowed, and A--D label the benchmark models.}
  \label{fig:cmb_constraints}
\end{figure}

For a given $Q_0$, we choose the self-coupling $\lambda$ so that the amplitude
matches the \textit{Planck} measurement, $\Delta_\mathcal{R}^2=A_s\simeq2.1\times10^{-9}$.
The model must also satisfy $n_s=0.9649\pm0.0042$~\cite{Planck:2018vyg},
$r<0.036$~\cite{BICEP:2021xfz} and $T>H$. The resulting constraints are
displayed in Fig.~\ref{fig:cmb_constraints}.

\begin{figure}
  \includegraphics[width=0.85\columnwidth]{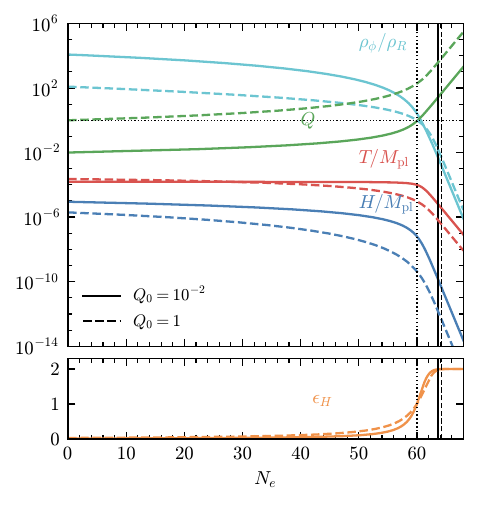}
  \caption{Background evolution in warm inflation with $V=\lambda\phi^4$ and $\Upsilon=C_T T$, for $Q_0=10^{-2}$, $\lambda=1.13\times10^{-15}$ (solid; $n_s=0.966$, $r=7.5\times10^{-3}$) and $Q_0=1$, $\lambda=7.29\times10^{-16}$ (dashed; $n_s=0.968$, $r=3.2\times10^{-4}$). Inflation ends when $\epsilon_H=1$, 60 e-folds after the pivot scale exits the horizon, and radiation domination begins when $\epsilon_H\simeq2$.}
  \label{fig:wi_background}
\end{figure}

Among the models allowed by the CMB (Fig.~\ref{fig:cmb_constraints}) we pick
two benchmarks: a weakly dissipative one with $Q_0=10^{-2}$ and a strongly
dissipative one with $Q_0=1$. Their background evolution is plotted in
Fig.~\ref{fig:wi_background}. Recall that $Q\equiv\Upsilon/3H$ measures how
effectively the inflaton loses energy to the SM radiation compared with Hubble
friction. In both benchmarks $Q$ increases monotonically during and after
inflation, so $\rho_\phi/\rho_r$ keeps falling and equals one shortly before
the end of inflation, after which radiation takes over. Warm inflation thus
leads smoothly from the quasi-de Sitter stage into the radiation-dominated
era, with no separate reheating phase. Over the final e-folds of inflation the
temperature drops only slowly, reaching $T_e\sim10^{-5}\,M_P$ at the end ($T_e\simeq9.0\times10^{-6}\,M_P\simeq2.2\times10^{13}$~GeV for $Q_0=1$, the benchmark used below),
well above the electroweak scale. For $Q_0=1$, $T$ is roughly nine
times higher fifteen e-folds earlier. The Hubble rate decreases as the inflaton rolls down the potential,
by a factor $\simeq2.4$ over the last e-fold and $\simeq200$ over the last fifteen. Once inflation is over, both
quantities decrease quickly, with $T\propto a^{-1}$ and $H\propto a^{-2}$
during radiation domination.

\section{Dark Matter Production}
\label{sec:production}

Because the DM interacts with the SM only through spin-2 exchange, its abundance stays far below the
equilibrium value, $n_X \ll n_X^{\rm eq}$, so the inverse processes can be
neglected. The number density then evolves according to
\begin{equation}
    \frac{1}{a^3}\frac{\mathrm{d}}{\mathrm{d}t}\left(n_X a^3\right)
    = \mathcal{R}(T),
    \label{eq:boltzmann}
\end{equation}
where $\mathcal{R}(T)$ is the DM production rate per unit volume. For an initial species
$i$ with mass $m_i$ and $g_i$ internal degrees of freedom, and with
Maxwell--Boltzmann distributions for the initial states, the rate
is~\cite{Gondolo:1990dk}
\begin{multline}
\mathcal{R}_i(T) = \frac{S_i\, g_i^2\, T}{16\,\pi^4}
  \int_{s_{\min}}^{\infty}\mathrm{d}s\;\sigma_{i\to X}(s) \\
  \times\left(s-4m_i^2\right)\sqrt{s}\;
  K_1\!\left(\frac{\sqrt{s}}{T}\right),
\label{eq:rate_sigma}
\end{multline}
with $s_{\min} = 4\max(m_i^2, m_X^2)$ and $K_1$ the modified Bessel function of the
second kind. The rate includes a factor of $2$, since every annihilation yields two DM
particles. The factor $S_i$ accounts for the initial-state symmetry: $S_i=1/2$ for
identical particles (real scalars and vector bosons) and $S_i=1$ for a Dirac fermion,
whose $\psi$ and $\bar\psi$ are distinct. If the bath contains $N_i$ species of type $i$,
the total rate is $\mathcal{R}(T) = \sum_i N_i\,\mathcal{R}_i(T)$.

It is convenient to work with the yield $Y_X \equiv n_X/\mathfrak{s}$, where
$\mathfrak{s} = \frac{2\pi^2}{45}\, g_{*s}\, T^3$ is the entropy density of the bath. We
use the number of e-folds $N_e$ as the time variable, defined by
$\mathrm{d}N_e \equiv H\,\mathrm{d}t$ so that $a \propto e^{N_e}$, and assume that no DM
is present at the initial time $N_{e,0}$. Integrating Eq.~\eqref{eq:boltzmann} gives
\begin{equation}
Y_X(N_e) = \frac{45}{2\pi^2 g_{*s}}\,\frac{e^{-3N_e}}{T^3(N_e)}
\int_{N_{e,0}}^{N_e} \mathcal{I}_X(N_e')\,\mathrm{d}N_e' ,
\label{eq:yield_integral}
\end{equation}
with
\begin{equation}
\mathcal{I}_X(N_e) \equiv e^{3N_e}\,\frac{\mathcal{R}\big(T(N_e)\big)}{H(N_e)}.
\label{eq:IX}
\end{equation}
This is the rate at which the comoving number density
$\mathcal{N}_X \equiv e^{3N_e} n_X$ grows, i.e.\
$\mathcal{I}_X = \mathrm{d}\mathcal{N}_X/\mathrm{d}N_e$. Note that the entropy of the bath is
not conserved during WI, because the inflaton keeps feeding radiation into it, and
therefore $Y_X$ reaches its final constant value only after WI has ended.

\subsection{Result: DM Production Rate}
\label{sec:production_rate}

\begin{figure}
    \centering
    \includegraphics[width=0.85\linewidth]{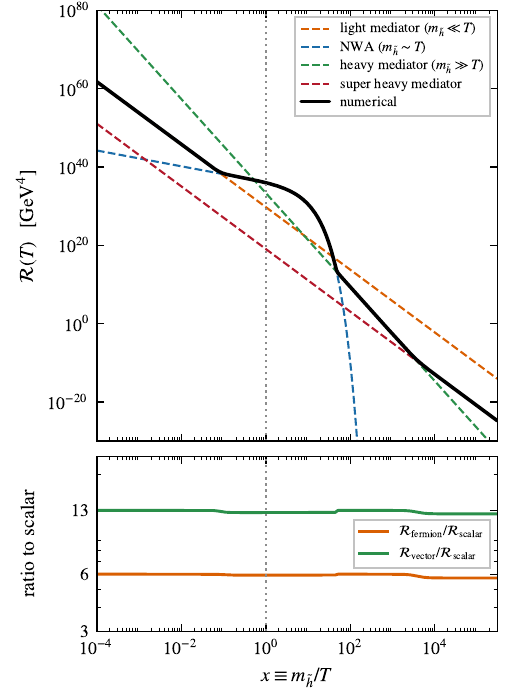}
    \caption{Top: DM production rate $\mathcal{R}(T)$ for scalar DM as a function of
    $x\equiv m_{\tilde h}/T$, for $m_{\tilde h}=10^{12}$~GeV, $\Lambda=10^{16}$~GeV and
    $g_{\rm SM}=g_{\rm DM}=1$. The solid line is the numerical result, and the dashed lines
    are the analytic limits. Bottom: ratio of the rates for fermion and vector DM to the
    scalar case.}
    \label{fig:rate}
\end{figure}

As a warm-up, we compute the DM production rate $\mathcal{R}(T)$ of
Eq.~\eqref{eq:rate_sigma} analytically and numerically for a fixed spin-2 mass
$m_{\tilde h}$ and scale $\Lambda$, as a function of $x\equiv m_{\tilde h}/T$. The numerical
result is compared with the analytic limits in the four relevant regimes: graviton
exchange, the light-mediator limit ($m_{\tilde h}\ll T$), the narrow-width approximation
(NWA, $m_{\tilde h}\sim T$) and the heavy-mediator limit ($m_{\tilde h}\gg T$), as shown in
Fig.~\ref{fig:rate}.

In the following limits, the rate for scalar DM can be obtained analytically from
Eq.~\eqref{eq:rate_sigma}:

    \textbf{Light mediator} ($m_{\tilde h}\ll T$). The mass can be neglected, and
    the mediator behaves like a massless spin-2 particle with coupling $1/\Lambda$,
    \begin{equation}
        \mathcal{R}_{\tilde h}(T)
        \simeq 5.7\times10^{-3}\,g_{\rm SM}^2g_{\rm DM}^2\,\frac{T^8}{\Lambda^4}.
    \label{eq:Rlight}
    \end{equation}

    \textbf{Narrow-width approximation} ($m_{\tilde h}\sim T$). The mediator is
    produced on shell, and the Breit--Wigner factor reduces to a delta function,
    \begin{equation}
        \mathcal{R}_{\tilde h}(T)=\frac{209}{96\,\pi^3}\,
        \frac{g_{\rm SM}^2g_{\rm DM}^2}{g_{\rm DM}^2+430\,g_{\rm SM}^2}\,
        \frac{m_{\tilde h}^5\,T}{\Lambda^2}\,K_1\!\left(\frac{m_{\tilde h}}{T}\right).
    \label{eq:NW}
    \end{equation}

    \textbf{Heavy mediator} ($m_{\tilde h}\gg T$). The mediator is integrated out, and
    \begin{equation}
        \mathcal{R}_{\tilde h}(T)
        \simeq 21.9\,g_{\rm SM}^2g_{\rm DM}^2\,\frac{T^{12}}{\Lambda^4\,m_{\tilde h}^4}.
    \label{eq:Hm}
    \end{equation}
    
    \textbf{Super heavy mediator} ($m_{\tilde h}\gtrsim 16\,(g_{\rm SM}g_{\rm DM})^{1/2}(M_P/\Lambda)\,T$). The mediator contribution
    is further suppressed, $\mathcal{R}_{\tilde h}\propto m_{\tilde h}^{-4}$, and falls below the exchange of
    the massless graviton, so that
    \begin{equation}
        \mathcal{R}(m_{\tilde h}\to\infty,T)
        \simeq 3.7\times10^{-4}\,\frac{T^{8}}{M_P^{4}},
        \label{eq:SH}
    \end{equation}
    independent of $m_{\tilde h}$, $\Lambda$ and of the couplings $g_{\rm SM},g_{\rm DM}$.
    This condition compares the rates at equal $T$; for the final yield the crossover is at
    $m_{\tilde h}\gtrsim18\,(g_{\rm SM}g_{\rm DM})^{1/2}(M_P/\Lambda)\,T_e$.

Having obtained the production rate, we study its yield in the following subsection.

\subsection{Result: DM Yields}
\label{sec:DM_yields}

\begin{figure}
    \centering
    \includegraphics[width=0.85\linewidth]{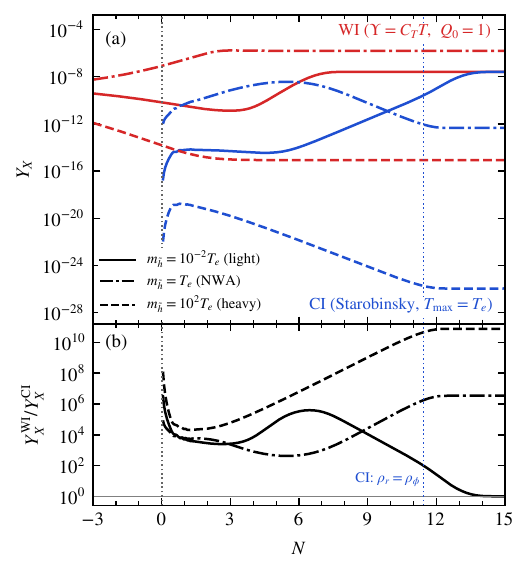}
    \caption{(a) Evolution of the DM yield $Y_X$ from graviton and massive spin-2 mediated freeze-in in warm inflation (red, $V=\lambda\phi^4$, $\Upsilon=C_T T$, $Q_0=1$) and cold inflation (blue, Starobinsky potential with perturbative reheating and $T_{\max}=T_e$), for $m_{\tilde h}=10^{-2}T_e$ (solid), $T_e$ (dot-dashed) and $10^{2}T_e$ (dashed), with $\Lambda=10^{16}$~GeV and $g_{\rm SM}=g_{\rm DM}=1$. $N=0$ marks the end of inflation, and the vertical blue line marks $\rho_r=\rho_\phi$ in cold inflation. (b) Ratio $Y_X^{\rm WI}/Y_X^{\rm CI}$ for $N>0$.}
    \label{fig:yield_WI_CI}
\end{figure}

Cold and warm inflation differ in when, and from which sources, DM can be produced
gravitationally; Fig.~\ref{fig:yield_WI_CI} compares the two.

In cold inflation the Universe supercools and contains no thermal
bath~\cite{Berera:1995ie}. Once inflation ends, the inflaton condensate oscillates
coherently around the minimum of its potential, and its quanta can be viewed as particles
at rest with energy $m_\phi$. During this reheating stage, DM is produced gravitationally by
condensate scattering, $\phi\phi\to XX$, which is kinematically possible only if
$m_X<m_\phi$~\cite{Ema:2018ucl,Mambrini:2021zpp}. The SM bath does not exist during
inflation and is created only in reheating, through inflaton
decays~\cite{Allahverdi:2010xz}. Hence the scattering $\mathrm{SM}\,\mathrm{SM}\to XX$
operates only from reheating onward, and it is generally subdominant, since the inflaton
dominates the energy density throughout this stage~\cite{Mambrini:2021zpp,Clery:2021bwz}.

In warm inflation, by contrast, the SM bath is present already during inflation, with
$T>H$, and the scattering $\mathrm{SM}\,\mathrm{SM}\to XX$ is active from the start. DM is
therefore produced during inflation itself, at temperatures up to $T_e$, and its subsequent
yield is set by how much of it is produced before, and how strongly it is diluted after,
the end of inflation.

To compare the two histories on equal footing, Fig.~\ref{fig:yield_WI_CI} includes only the
channel $\mathrm{SM}\,\mathrm{SM}\to XX$ in both cases, with the maximal bath temperature of
cold inflation set equal to $T_e$ of warm inflation. The outcome depends strongly on the
mediator mass. For a light mediator, $m_{\tilde h}\ll T_e$, the two final yields coincide
($Y_X^{\rm WI}/Y_X^{\rm CI}\simeq1$): production is dominated by on-shell $\tilde h$ at
$T\sim m_{\tilde h}$, which occurs after inflation in both scenarios, so the earlier history
is washed out. For $m_{\tilde h}\sim T_e$ (NWA) the warm-inflation yield is larger by a
factor $\simeq3.5\times10^{6}$, and for $m_{\tilde h}\gg T_e$ by up to $\simeq7.6\times10^{10}$.
In these cases production in warm inflation takes place around the end of inflation, at
$T\simeq T_e$, whereas in cold inflation it is exponentially suppressed, because the bath
never exceeds $T_e$ and only exists during reheating. In addition, the yield produced during
reheating is diluted by the entropy released in inflaton decays, which is visible as the
decrease of $Y_X$ in cold inflation after its peak.

\begin{figure}
    \centering
    \includegraphics[width=0.85\linewidth]{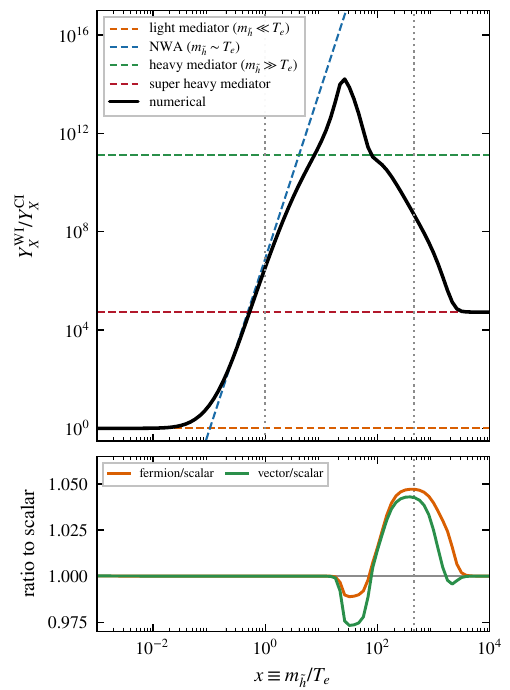}
    \caption{Ratio of the final yields in warm and cold inflation, $Y_X^{\rm WI}/Y_X^{\rm CI}$, versus $x\equiv m_{\tilde h}/T_e$ for $\Lambda=10^{16}$~GeV and $g_{\rm SM}=g_{\rm DM}=1$ (WI with $Q_0=1$; CI with $T_{\max}=T_e$). \emph{Top:} scalar DM; the black curve is the numerical result and the dashed curves are the analytic estimates in each regime. \emph{Bottom:} the same ratio for fermion and vector DM, normalized to the scalar case. The ratio tends to $1$ for $x\to0$ and to the graviton value $\simeq5\times10^{4}$ for $x\gtrsim10^{2}$, and is independent of the DM spin up to a few percent in the crossover region.}
    \label{fig:yieldratio}
\end{figure}

Consequently, the advantage of warm inflation grows with the mediator mass, until the graviton contribution takes over. This statement
concerns the ratio $Y_X^{\rm WI}/Y_X^{\rm CI}$; the absolute warm-inflation yield is not
monotonic in $m_{\tilde h}$, as it is largest for $m_{\tilde h}\sim T_e$ and decreases again
for $m_{\tilde h}\gg T_e$, where even the warm bath cannot overcome the Boltzmann suppression, as shown in Fig.~\ref{fig:yieldratio}. This figure also demonstrates that the result does not depend strongly on the DM spin. Hence, from now on, we only consider the scalar model.

\section{Relic Abundance}
\label{sec:relic_freezein}

Having established how the yield of $X$ evolves, we now require that $X$ accounts for all of the
dark matter, $\Omega_Xh^2=0.12$~\cite{Planck:2018vyg}. Once production has stopped, the yield
$Y_X^\infty$ is conserved, and the present abundance is
\begin{equation}
\Omega_Xh^2=\frac{m_X\,Y_X^\infty\,s_0\,h^2}{\rho_c}
\simeq2.74\times10^{8}\left(\frac{m_X}{\rm GeV}\right)Y_X^\infty ,
\label{eq:omega}
\end{equation}
where $s_0=\frac{2\pi^2}{45}g_{*s}(t_0)T_0^3$ with $g_{*s}(t_0)=43/11$ and $T_0=2.725$~K is the
present entropy density, and $\rho_c/h^2=1.05\times10^{-5}~{\rm GeV\,cm^{-3}}$.

We first derive $Y_X^\infty$ analytically in the different mediator-mass regimes, and then compare with the full
numerical solution. Take $N_e=0$ at the end of warm inflation ($\epsilon_H=1$), where $T=T_e$ and
$\rho_\phi\simeq\rho_r$, so that $\rho\simeq2\rho_r$ and
\begin{equation}
  H_e=\kappa_H\,\frac{T_e^{2}}{M_P}, \qquad \kappa_H = \pi \sqrt{g_*/45}\simeq4.84 .
\end{equation}
Since the inflaton keeps heating the bath for $\sim1$--$2$ e-folds after $N_e=0$, the comoving entropy grows by
$\mathcal D\equiv(aT)^3_\infty/(aT)^3_e\simeq19$ (for $Q_0=1$). Eq.~\eqref{eq:yield_integral} then gives
\begin{equation}
  Y_X^\infty=\frac{45}{2\pi^2g_*}\,\frac{M_P}{\kappa_H\,T_e^{5}\,\mathcal D}
  \int\!\mathrm{d}N\,e^{3N}\,\frac{H_e}{H(N)}\,\mathcal R\big(T(N)\big).
  \label{eq:Yinf}
\end{equation}
Combining Eqs.~\eqref{eq:Yinf} and \eqref{eq:omega} give relic abundance in each regime as following,

    \textbf{Light mediator} ($m_{\tilde h}\ll T_e$, off-shell term):
    \begin{equation}
    \Omega_Xh^2\simeq8.2\times10^{-13}\,g_{\rm SM}^2g_{\rm DM}^2
    \Big(\frac{M_P}{\Lambda}\Big)^{4}\frac{m_X}{\rm GeV}.
  \end{equation}

  \textbf{Narrow-width approximation, $m_{\tilde h}\lesssim T_e$} (on-shell production at $T\sim m_{\tilde h}$ after inflation):
  \begin{equation}
    \Omega_Xh^2\simeq5.7\times10^{5}\,
      \frac{g_{\rm SM}^2g_{\rm DM}^2}{g_{\rm DM}^2+430\,g_{\rm SM}^2}\,
      \frac{M_P\,m_{\tilde h}}{\Lambda^{2}}\;\frac{m_X}{\rm GeV}.
  \end{equation}

  \textbf{Narrow-width approximation, $m_{\tilde h}\sim T_e$} (production around the end of inflation):
  \begin{multline}
    \Omega_Xh^2\simeq1.8\times10^{7}\,
      \frac{g_{\rm SM}^2g_{\rm DM}^2}{g_{\rm DM}^2+430\,g_{\rm SM}^2}\,
      \frac{M_PT_e}{\Lambda^{2}}\\ \times x^{2.56}\,e^{-4.0\sqrt{x}-0.016\,x}\;\frac{m_X}{\rm GeV}.
  \end{multline}
  This fit reproduces the numerical background integral within $7\%$ for $1\lesssim x\lesssim300$.
  The suppression $\sim e^{-4\sqrt{x}}$ is weaker than the $e^{-x}$ of a bath capped at $T_e$, because
  at large $x$ the production occurs earlier during inflation, when the bath is hotter than $T_e$.

  \textbf{Heavy mediator} ($T_e\ll m_{\tilde h}<\Lambda$):
  \begin{equation}
    \Omega_Xh^2\simeq6.0\times10^{-9}\,g_{\rm SM}^2g_{\rm DM}^2
      \Big(\frac{M_PT_e}{\Lambda\,m_{\tilde h}}\Big)^{4}\frac{m_X}{\rm GeV}.
  \end{equation}

  \textbf{Super heavy} ($m_{\tilde h}\gtrsim18\,(g_{\rm SM}g_{\rm DM})^{1/2}(M_P/\Lambda)\,T_e$): the $\tilde h$ contribution is negligible, leaving the massless-graviton floor,
  \begin{equation}
    \Omega_Xh^2\simeq5.4\times10^{-14}\,\frac{m_X}{\rm GeV},
    \label{eq:Om_h}
  \end{equation}
  independent of $\Lambda$, $m_{\tilde h}$ and the couplings. It reaches $0.12$ for $m_X\simeq2\times10^{12}$~GeV.
  This regime lies inside the EFT ($m_{\tilde h}<\Lambda$) only for $\Lambda\gtrsim3\times10^{16}$~GeV.

\begin{figure}
    \centering
    \includegraphics[width=0.85\linewidth]{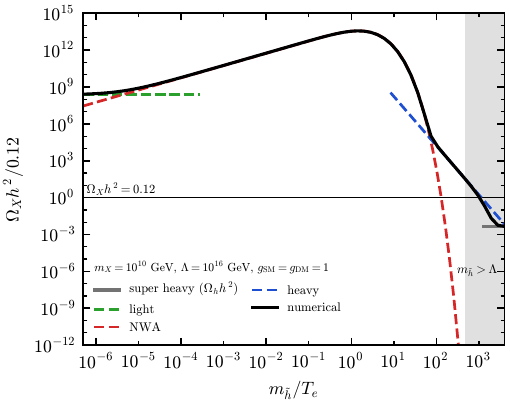}
    \caption{Relic abundance $\Omega_Xh^2/0.12$ versus $m_{\tilde h}/T_e$ for scalar DM in warm inflation, with $m_X=10^{10}$~GeV, $\Lambda=10^{16}$~GeV and $g_{\rm SM}=g_{\rm DM}=1$. The black curve is the numerical result, and the dashed curves are the analytic estimates for the light, NWA, heavy and super-heavy mediator regimes. The horizontal line marks $\Omega_Xh^2=0.12$, and the grey band marks $m_{\tilde h}>\Lambda$, where the EFT breaks down.}
    \label{fig:omega}
\end{figure}

We compare these analytic estimates with the numerical result in Fig.~\ref{fig:omega}, for $m_X=10^{10}$~GeV.
The abundance peaks at $m_{\tilde h}\simeq1.4\,T_e$, where $\tilde h$ is produced on shell. For smaller masses it
decreases as $m_{\tilde h}$, following the on-shell production at $T\sim m_{\tilde h}$, and for $m_{\tilde h}\gtrsim50\,T_e$ the
contact-interaction term $\propto m_{\tilde h}^{-4}$ takes over until the abundance reaches the graviton floor for a
super heavy mediator.

To study many models at once, we parametrize $g_{\rm SM}=g\cos\theta$ and $g_{\rm DM}=g\sin\theta$ with fixed $g$.
The graviton does not depend on $\theta$, while the $\tilde h$ contribution scales as $(g_{\rm SM}g_{\rm DM})^2= g^4\sin^2 2\theta/4$. Thus $\theta=0,\pi/2,\pi$ give graviton-only production, and $\theta$ and $\pi-\theta$ are equivalent, so we consider $\theta\in[0,\pi/2]$. Since the $\tilde h$ contribution depends on $(\Lambda,g)$ only through $\Lambda/g$, we set $g=1$ without loss of generality, and $\Lambda$ below stands for $\Lambda/g$. Unless stated otherwise, we take $\Lambda=10^{16}$~GeV, so that $T_e/\Lambda\simeq2\times10^{-3}$ and the effective theory is valid at the typical collision energies $\sqrt s\sim T_e$.

\begin{figure}
    \centering
    \includegraphics[width=0.85\linewidth]{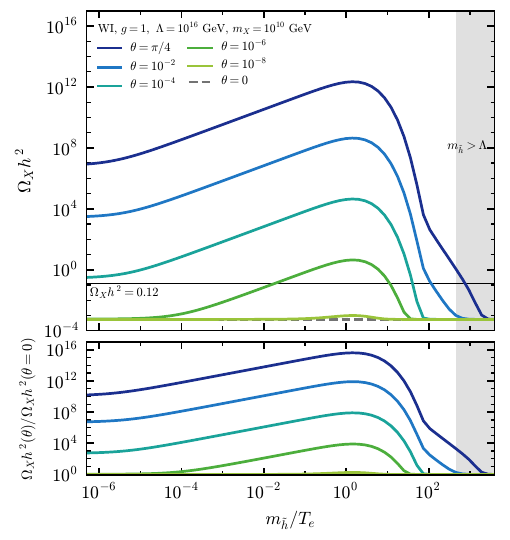}
    \caption{Top: $\Omega_Xh^2$ in warm inflation versus $m_{\tilde h}/T_e$ for several $\theta$ ($g_{\rm SM}=g\cos\theta$, $g_{\rm DM}=g\sin\theta$), with $g=1$, $\Lambda=10^{16}$~GeV and $m_X=10^{10}$~GeV. The dashed line is the massless-graviton contribution ($\theta=0$). Bottom: ratio $\Omega_Xh^2(\theta)/\Omega_Xh^2(\theta=0)$. The grey band is $m_{\tilde h}>\Lambda$.}
    \label{fig:omega_fraction}
\end{figure}

We first ask for which mediator mass the massive spin-2 contributes most to the relic abundance. Fig.~\ref{fig:omega_fraction} shows $\Omega_Xh^2$ in warm inflation as a function of $m_{\tilde h}/T_e$ for several $\theta$, together with its ratio to the graviton value, $\Omega_Xh^2(\theta=0)$. For every $\theta$ the massive contribution peaks at $m_{\tilde h}/T_e\simeq1.4$. It decreases for lighter mediators and drops steeply for $m_{\tilde h}\gtrsim10\,T_e$, after which $\Omega_Xh^2$ approaches the graviton floor. 

\begin{figure}
    \centering
    \includegraphics[width=0.85\linewidth]{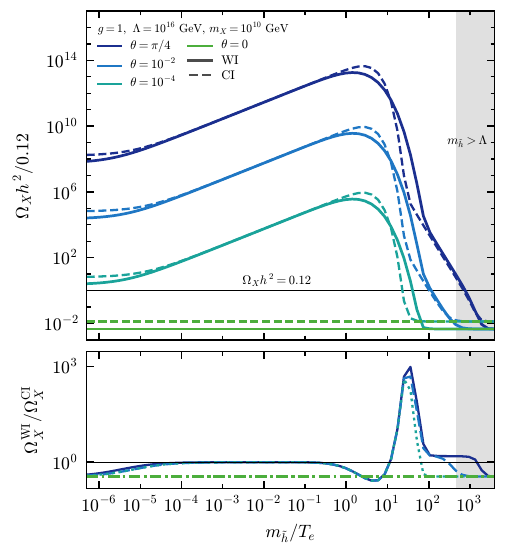}
    \caption{Top: total $\Omega_Xh^2/0.12$ versus $m_{\tilde h}/T_e$ for several $\theta$ in warm inflation (solid) and cold inflation (dashed, instantaneous reheating with $T_{\rm RH}=T_e$), with $g=1$, $\Lambda=10^{16}$~GeV and $m_X=10^{10}$~GeV. Bottom: ratio $\Omega_X^{\rm WI}/\Omega_X^{\rm CI}$. The grey band is $m_{\tilde h}>\Lambda$.}
    \label{fig:omega_WI_CI}
\end{figure}

So far we have only considered the relic abundance in warm inflation (WI). We now compare it with cold inflation (CI) for different $\theta$, assuming instantaneous reheating with $T_{\rm RH}=T_e$ for CI, so the two cases differ only in the thermal history before radiation domination. This is the most favorable case for CI, and it differs from the Starobinsky CI of Sec.~\ref{sec:DM_yields}, for which the advantage of WI is orders of magnitude larger. Fig.~\ref{fig:omega_WI_CI} shows that WI and CI give almost the same $\Omega_Xh^2$ for $m_{\tilde h}\lesssim0.1\,T_e$, whenever the massive spin-2 contribution dominates. Around $m_{\tilde h}\sim T_e$ the WI abundance is smaller, by up to a factor $\simeq4$. For $m_{\tilde h}\gg T_e$, WI produces far more than CI: the ratio $\Omega_X^{\rm WI}/\Omega_X^{\rm CI}$ reaches $\sim10^{2}$--$10^{3}$ at $m_{\tilde h}\simeq30\,T_e$, because CI is Boltzmann suppressed for $m_{\tilde h}>T_{\rm RH}$ while WI is not. For $\theta=0$ the ratio is $\simeq0.35$ for all $m_{\tilde h}$.

\begin{figure*}
    \centering
    \includegraphics[width=\linewidth]{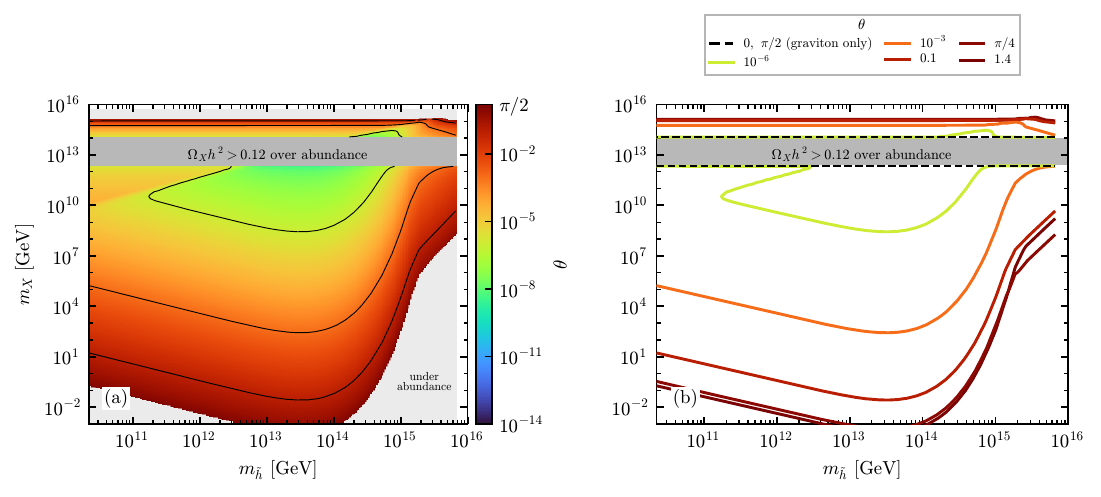}
    \caption{Scalar DM in warm inflation ($Q_0=1$) for $\Lambda=10^{16}$~GeV and $g=1$.
    (a) The value of $\theta\in[0,\pi/2]$ giving $\Omega_Xh^2=0.12$ in the $(m_{\tilde h},m_X)$ plane. In the dark grey region the graviton alone overproduces DM, and in the light grey region DM is underproduced for any $\theta$.
    (b) Contours of $\Omega_Xh^2=0.12$ at fixed $\theta$. The dashed curve is the graviton-only case ($\theta=0,\pi/2$).}
    \label{fig:relic_plane}
\end{figure*}

Having studied the relic abundance in warm inflation and compared it with cold inflation, we now determine the parameters that reproduce the observed value. For each $(m_{\tilde h},m_X)$ we solve Eq.~\eqref{eq:omega} for the $\theta$ that gives $\Omega_Xh^2=0.12$, as shown in Fig.~\ref{fig:relic_plane}. 

\begin{figure}
    \centering
    \includegraphics[width=0.85\linewidth]{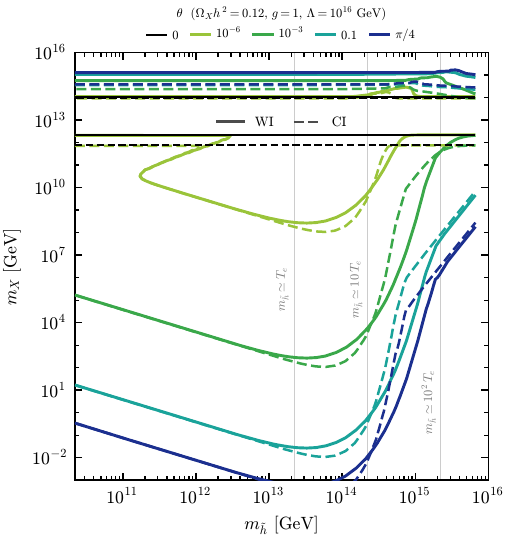}
    \caption{Contours of $\Omega_Xh^2=0.12$ in the $(m_{\tilde h},m_X)$ plane at fixed $\theta$ for warm inflation (solid) and cold inflation (dashed, instantaneous reheating with $T_{\rm RH}=T_e$), with $\Lambda=10^{16}$~GeV and $g=1$. The black lines are the graviton-only case ($\theta=0$).}
    \label{fig:relic_plane_WI_CI}
\end{figure}

Another question is how the $(m_{\tilde h},m_X)$ that reproduce the observed abundance shift between cold and warm inflation. Fig.~\ref{fig:relic_plane_WI_CI} compares the curves $\Omega_Xh^2=0.12$ at fixed $\theta$ in the two cases, with instantaneous reheating at $T_{\rm RH}=T_e \equiv 2.2 \times 10^{13}$ GeV for CI. For $m_{\tilde h}\lesssim0.1\,T_e$ the curves coincide, so the same $\theta$ gives the same $m_X$ in both scenarios. For $T_e\lesssim m_{\tilde h}\lesssim10\,T_e$, cold inflation produces $1.5$--$4$ times more DM, so it requires an $m_X$ smaller by the same factor than warm inflation for the same $\theta$. For larger $m_{\tilde h}$ the shift reverses for $\theta\gtrsim0.1$: the curves cross at $m_{\tilde h}\simeq10$--$15\,T_e$, and for $m_{\tilde h}\gtrsim10^{2}\,T_e$ the WI value of $m_X$ is about $0.5$--$0.6$ times the CI one. The graviton-only boundary ($\theta=0$) also moves slightly, since the CI graviton abundance is about $2.8$ times larger.

\section{Conclusion}
\label{sec:conclusion}

We studied the simplest extension of the SM in which a massive spin-2 particle
acts as a portal in addition to the graviton. The model is motivated by
Kaluza--Klein gravity and massive gravity (Sec.~\ref{sec:model}). We parametrized
the couplings of the massive spin-2 field to the visible and dark sectors as
$g_{\rm SM}=g\cos\theta$ and $g_{\rm DM}=g\sin\theta$, with $g=1$ fixed, so that
the model is controlled by the mixing angle $\theta$ at fixed $\Lambda$. For $\theta=0$ we
have $g_{\rm DM}=0$ and $g_{\rm SM}=1$. The massive spin-2 field then decouples from the DM,
and only the graviton portal of Einstein gravity remains. We studied DM production
in a WI background and asked how the massive spin-2 portal
contributes to the relic abundance and how the result differs from CI.

In Sec.~\ref{sec:WI}, we constructed the WI background with a quartic potential,
$V(\phi)=\lambda\phi^{4}$, and a dissipation coefficient linear in the temperature,
$\Upsilon\propto T$. Requiring that $n_s$, $r$ and $A_s$ agree with the Planck 2018
observations~\cite{Planck:2018jri,Planck:2018vyg,BICEP:2021xfz} fixes the model
parameters, and for $Q_0=1$ the bath temperature at the end of inflation is
$T_e\simeq2.2\times10^{13}$~GeV.

In Sec.~\ref{sec:production_rate}, we computed the production rate
$\mathcal{R}(T)$ numerically and analytically (Fig.~\ref{fig:rate}). The graviton portal gives
$\mathcal{R}\propto T^{8}/M_P^{4}$, independent of $g_{\rm SM}$ and $g_{\rm DM}$.
For a light mediator ($m_{\tilde h}\ll T$), the massive spin-2 portal gives
$\mathcal{R}\propto g_{\rm SM}^{2}g_{\rm DM}^{2}\,T^{8}/\Lambda^{4}$.
Near resonance ($m_{\tilde h}\sim T$), $\tilde h$ is produced on-shell and then
decays to $XX$, and in the narrow-width approximation
\begin{equation}
  \mathcal{R}\propto \frac{g_{\rm SM}^{2}g_{\rm DM}^{2}}{g_{\rm DM}^{2}+430\,g_{\rm SM}^{2}}\,
  \frac{m_{\tilde h}^{5}\,T\,K_1(m_{\tilde h}/T)}{\Lambda^{2}} .
\end{equation}
For a heavy mediator ($m_{\tilde h}\gg T$), the rate becomes
$\mathcal{R}\propto g_{\rm SM}^{2}g_{\rm DM}^{2}\,T^{12}/(\Lambda^{4}m_{\tilde h}^{4})$.
It is suppressed by $m_{\tilde h}^{-4}$, but it has the steepest temperature
dependence, so production is dominated by the highest temperature, $T\simeq T_e$.
For a super-heavy mediator, the contribution of $\tilde h$ is negligible and the relic
abundance is set by the graviton portal alone. The DM spin changes only the overall
coefficient of $\mathcal{R}(T)$, not its temperature or mass dependence, and the
WI/CI yield ratio is nearly independent of it, so we restricted ourselves to scalar DM.

In Sec.~\ref{sec:DM_yields}, we compared the DM yield in WI with that in CI with
perturbative reheating (Starobinsky potential, $T_{\max}=T_e$). For a light mediator,
$m_{\tilde h}\ll T_e$, the two yields coincide, because production at $T\sim m_{\tilde h}$
happens after inflation in both cases. For $m_{\tilde h}\sim T_e$ the WI yield is larger
by a factor $\simeq3.5\times10^{6}$, and for $m_{\tilde h}\gg T_e$ by up to
$\simeq7.6\times10^{10}$ (Fig.~\ref{fig:yieldratio}). In WI the bath reaches $T\simeq T_e$
at the end of inflation, whereas in CI it is created later and is exponentially
suppressed at that temperature.

In Sec.~\ref{sec:relic_freezein}, we computed the relic abundance $\Omega_X h^2$
(Fig.~\ref{fig:omega}). The graviton portal sets a model-independent floor,
$\Omega_Xh^2\simeq5.4\times10^{-14}\,m_X/{\rm GeV}$, which reaches $0.12$ for
$m_X\simeq2\times10^{12}$~GeV. The massive spin-2 portal adds to it, and the
total is largest at $m_{\tilde h}\simeq1.4\,T_e$, where $\tilde h$ is produced
on-shell. There it can exceed the graviton floor by up to $\sim10^{15}$
(Fig.~\ref{fig:omega_fraction}). Compared with CI with instantaneous reheating,
$T_{\rm RH}=T_e$, which is the most favorable case for CI, the WI abundance is the same
for $m_{\tilde h}\lesssim0.1\,T_e$, smaller by up to a factor $\simeq4$ around
$m_{\tilde h}\sim T_e$, and larger by $\sim10^{2}$--$10^{3}$ at $m_{\tilde h}\simeq30\,T_e$
(Fig.~\ref{fig:omega_WI_CI}). The enhancement for heavy mediators arises because
$\mathcal{R}\propto T^{12}$ is the most sensitive to the maximum temperature.

Finally, for each $(m_{\tilde h},m_X)$ we determined the mixing angle $\theta$ that gives
$\Omega_X h^2=0.12$ in WI (Fig.~\ref{fig:relic_plane}). Compared with CI
(Fig.~\ref{fig:relic_plane_WI_CI}), the curves of constant $\theta$ coincide for
$m_{\tilde h}\lesssim0.1\,T_e$. For $T_e\lesssim m_{\tilde h}\lesssim10\,T_e$, CI
requires a smaller $m_X$ by a factor $1.5$--$4$. The curves cross at
$m_{\tilde h}\simeq10$--$15\,T_e$, and for $m_{\tilde h}\gtrsim10^{2}\,T_e$ the value of
$m_X$ in WI is about $0.5$--$0.6$ times that in CI.

Our results rely on the linearized Fierz--Pauli description of the massive spin-2 field
and on an effective theory with $\Lambda=10^{16}$~GeV. Exploring the nonlinear regime of
massive gravity, where the self-interactions of $\tilde h_{\mu\nu}$ become important,
would likely require numerical relativity~\cite{Hinterbichler2012,deRham2014}, and we
leave this for future work.

\appendix

\section{Derivation of the Boltzmann equation}
\label{app:boltzmann}

We derive Eqs.~\eqref{eq:boltzmann} and \eqref{eq:rate_sigma} for the process
$i(p_1)+i(p_2)\to X(p_3)+X(p_4)$, where $i$ is an SM species of mass $m_i$ and $X$ is the DM.
We use the shorthand
\begin{align}
  \mathrm{d}\Pi_j &\equiv \frac{\mathrm{d}^3p_j}{(2\pi)^32E_j},\\
  \mathrm{d}\Phi &\equiv\mathrm{d}\Pi_3\,\mathrm{d}\Pi_4\,(2\pi)^4\delta^4(p_1+p_2-p_3-p_4).
\end{align}

\subsection{Boltzmann equation}
In an expanding universe, $\dot n_X+3Hn_X=a^{-3}\,\mathrm{d}(n_Xa^3)/\mathrm{d}t$. For this process, with all
internal states summed in $\sum|\mathcal M|^2$,
\begin{align}
  \frac{1}{a^3}\frac{\mathrm{d}(n_Xa^3)}{\mathrm{d}t}
  &=2S_i\int\mathrm{d}\Pi_1\,\mathrm{d}\Pi_2\int\mathrm{d}\Phi\,\sum|\mathcal M|^2
  \nonumber\\
  &\quad\times\Big[f_1f_2(1\pm f_3)(1\pm f_4)
  \nonumber\\
  &\qquad\;-f_3f_4(1\pm f_1)(1\pm f_2)\Big].
  \label{eq:C_full}
\end{align}
The factor $2$ counts the two DM particles produced per reaction, and $S_i$ is the initial-state symmetry
factor ($S_i=\tfrac12$ for identical particles, $S_i=1$ for a Dirac fermion). The upper (lower) sign is for
bosons (fermions).

Freeze-in allows three simplifications. First, $X$ never thermalizes, so $f_{3,4}\ll1$: the blocking factors
$1\pm f_{3,4}$ are set to one and the inverse reaction $\propto f_3f_4$ is dropped. This is the condition
$n_X\ll n_X^{\rm eq}$ of the main text. Second, the SM particles are in thermal equilibrium at temperature $T$
with zero chemical potential. Third, we use the Maxwell--Boltzmann form $f_{1,2}=e^{-E_{1,2}/T}$; we checked
that Bose--Einstein and Fermi--Dirac statistics change the rate by less than about $1\%$ for off-shell
production and about $10\%$ on-shell. Then
\begin{multline}
  \frac{1}{a^3}\frac{\mathrm{d}(n_Xa^3)}{\mathrm{d}t}
  =2S_i\int\mathrm{d}\Pi_1\,\mathrm{d}\Pi_2\;e^{-(E_1+E_2)/T} \\
  \times \int\mathrm{d}\Phi\sum|\mathcal M|^2 .
  \label{eq:C_MB}
\end{multline}

\subsection{Final-state integral and cross section}
The final-state integral is Lorentz invariant and depends only on $s=(p_1+p_2)^2$. Averaging over the $g_i^2$
initial states and summing over the final states, we define the cross section $\sigma(s)$ by
\begin{equation}
  \int\mathrm{d}\Phi\sum|\mathcal M|^2=4\,g_i^2\,\sigma(s)\,F,
  \label{eq:final_state}
\end{equation}
\begin{equation}
  F\equiv\sqrt{(p_1\!\cdot\!p_2)^2-m_i^4}=\tfrac12\sqrt{s\,(s-4m_i^2)} .
\end{equation}
In the center-of-mass frame the two-body phase space is
$\int\mathrm{d}\Phi=\frac{\beta_X}{8\pi}\int\frac{\mathrm{d}\Omega}{4\pi}$ with $\beta_X=\sqrt{1-4m_X^2/s}$,
and the amplitude does not depend on the azimuthal angle. With the factor $1/2$ for the two identical final-state
particles, the left-hand side of Eq.~\eqref{eq:final_state} equals $\beta_X\mathcal A^{(i)}/(32\pi)$, where
$\mathcal A^{(i)}$ is given in Eq.~\eqref{eq:Adef}. Solving for $\sigma$ reproduces Eq.~\eqref{eq:sigma},
\begin{equation}
  \sigma^{(i)}(s)=\frac{\mathcal A^{(i)}}{64\pi s\,g_i^2}\sqrt{\frac{s-4m_X^2}{s-4m_i^2}} .
\end{equation}
Inserting Eq.~\eqref{eq:final_state} into Eq.~\eqref{eq:C_MB} gives
\begin{equation}
  \frac{1}{a^3}\frac{\mathrm{d}(n_Xa^3)}{\mathrm{d}t}
  =2S_ig_i^2\!\int\!\frac{\mathrm{d}^3p_1\,\mathrm{d}^3p_2}{(2\pi)^6\,E_1E_2}\,
  e^{-(E_1+E_2)/T}\,\sigma\,F .
  \label{eq:C_sigma}
\end{equation}

\subsection{Change of variables}
Let $\theta$ be the angle between $\vec p_1$ and $\vec p_2$. Using $|\vec p|\,\mathrm{d}|\vec p|=E\,\mathrm{d}E$,
\begin{equation}
  \mathrm{d}^3p_1\,\mathrm{d}^3p_2=8\pi^2\,|\vec p_1|E_1\,\mathrm{d}E_1\,|\vec p_2|E_2\,\mathrm{d}E_2\,\mathrm{d}\cos\theta .
\end{equation}
From $s=2m_i^2+2E_1E_2-2|\vec p_1||\vec p_2|\cos\theta$ we have
$|\vec p_1||\vec p_2|\,\mathrm{d}\cos\theta=\tfrac12\mathrm{d}s$ at fixed energies. With
$E_\pm\equiv E_1\pm E_2$, so that $\mathrm{d}E_1\mathrm{d}E_2=\tfrac12\mathrm{d}E_+\mathrm{d}E_-$,
\begin{equation}
  \mathrm{d}^3p_1\,\mathrm{d}^3p_2=2\pi^2\,E_1E_2\;\mathrm{d}E_+\,\mathrm{d}E_-\,\mathrm{d}s .
\end{equation}
Requiring $|\cos\theta|\le1$ and an allowed final state fixes the integration region:
\begin{align}
  s&\ge\max(4m_i^2,\,4m_X^2),\\
  E_+&\ge\sqrt s,\\
  |E_-|&\le\sqrt{1-\frac{4m_i^2}{s}}\;\sqrt{E_+^2-s}.
\end{align}

\subsection{Integration}
Since $e^{-(E_1+E_2)/T}=e^{-E_+/T}$, and $\sigma$ and $F$ depend only on $s$, the $E_-$ integral gives the
length of its interval, $2\sqrt{1-4m_i^2/s}\,\sqrt{E_+^2-s}$. Multiplying by $F$,
\begin{equation}
  F\cdot2\sqrt{1-\frac{4m_i^2}{s}}\sqrt{E_+^2-s}=(s-4m_i^2)\sqrt{E_+^2-s}.
\end{equation}
The $E_+$ integral follows from $K_1(z)=z\int_1^\infty\mathrm{d}t\,e^{-zt}\sqrt{t^2-1}$ with $E_+=\sqrt s\,t$:
\begin{equation}
  \int_{\sqrt s}^\infty\!\mathrm{d}E_+\,e^{-E_+/T}\sqrt{E_+^2-s}
  =\sqrt s\,T\,K_1\!\Big(\frac{\sqrt s}{T}\Big).
\end{equation}
The remaining constants combine as $2S_ig_i^2\cdot2\pi^2/(2\pi)^6=S_ig_i^2/(16\pi^4)$, so
\begin{align}
  \frac{1}{a^3}\frac{\mathrm{d}(n_Xa^3)}{\mathrm{d}t}
  &=\frac{S_ig_i^2\,T}{16\pi^4}\int_{s_{\min}}^\infty\!\mathrm{d}s\;\sigma(s)
  \nonumber\\
  &\quad\times(s-4m_i^2)\sqrt s\,K_1\!\Big(\frac{\sqrt s}{T}\Big)
  \nonumber\\
  &\equiv\mathcal R_i(T),
\end{align}
which is Eq.~\eqref{eq:rate_sigma}. Summing over the $N_i$ species of each type, $\mathcal R=\sum_iN_i\mathcal R_i$,
gives Eq.~\eqref{eq:boltzmann}.

\subsection{Massless initial states}
For $m_i=0$ one has $\sigma s=\beta_X\mathcal A^{(i)}/(64\pi g_i^2)$, and the rate reduces to
\begin{align}
  \mathcal R(T)&=\frac{T}{1024\pi^5}\int_{4m_X^2}^\infty\!\mathrm{d}s\,\sqrt s\,
  K_1\!\Big(\frac{\sqrt s}{T}\Big)
  \nonumber\\
  &\quad\times\beta_X\sum_iN_iS_i\,\mathcal A^{(i)}(s).
\end{align}

\section{Decay widths, amplitudes and analytic rates}
\label{app:amplitudes}

\subsection{Decay widths}
With $r_j\equiv m_j^2/m_{\tilde h}^2$ and $\kappa_j$ the coupling of species $j$ ($g_{\rm SM}$ for the SM and $g_{\rm DM}$ for the DM), the partial widths of $\tilde h$ into a real scalar, a Dirac fermion
and a massive vector are
\begin{align}
  \Gamma_{\tilde h\to\varphi\varphi}&=N_\varphi\,\frac{\kappa_\varphi^2\,m_{\tilde h}^3}{960\pi\Lambda^2}\,(1-4r_\varphi)^{5/2},\\
  \Gamma_{\tilde h\to\psi\psi}&=N_\psi\,\frac{\kappa_\psi^2\,m_{\tilde h}^3}{160\pi\Lambda^2}\Big(1+\frac83\,r_\psi\Big)(1-4r_\psi)^{3/2},\\
  \Gamma_{\tilde h\to VV}&=N_V\,\frac{\kappa_V^2\,m_{\tilde h}^3}{960\pi\Lambda^2}\,
  (13+56\,r_V+48\,r_V^2)(1-4r_V)^{1/2}.
\end{align}
For massless SM particles with the universal coupling $g_{\rm SM}$ and $(N_\varphi,N_\psi,N_V)=(4,45,12)$,
\begin{equation}
  \Gamma_{\tilde h\to{\rm SM}}=\frac{4+270+156}{960\pi}\frac{g_{\rm SM}^2m_{\tilde h}^3}{\Lambda^2}
  =\frac{43\,g_{\rm SM}^2\,m_{\tilde h}^3}{96\pi\Lambda^2},
\end{equation}
which is the SM part of $\Gamma_{\tilde h}$ used in the main text. The decay into the DM adds the corresponding
partial width with $g_{\rm DM}$.

\subsection{Squared amplitudes}
Let $a$ be the spin of the SM species and $b$ the spin of the DM, and define
\begin{equation}
  \tau\equiv-t(s+t)=\frac{s^2}{4}\sin^2\theta\ \ge0 .
\end{equation}
The squared amplitudes, summed over all polarizations of the initial and final states, are
\begin{align}
  \big|\mathcal M^{ab}\big|^2_{h}&=\frac{\mathcal N_h^{ab}(s,\tau)}{M_P^4\,s^2},
  \label{eq:Mh_num}\\
  \big|\mathcal M^{ab}\big|^2_{\tilde h}&=\frac{g_{\rm SM}^2g_{\rm DM}^2}{\Lambda^4}\,
  \frac{\mathcal N_{\tilde h}^{ab}(s,\tau)}{(s-m_{\tilde h}^2)^2+m_{\tilde h}^2\Gamma_{\tilde h}^2},
  \label{eq:Mht_num}
\end{align}
with the numerators in Table~\ref{tab:numerators}. Integrating over $\cos\theta$ gives Eqs.~\eqref{eq:A_h} and
\eqref{eq:A_htilde} with the coefficients $a_i$ and $c_i$ of Table~\ref{tab:A_SM}.

\begin{table*}[t]
\caption{\label{tab:numerators}Numerators $\mathcal N_h^{ab}$ and $\mathcal N_{\tilde h}^{ab}$ of
Eqs.~\eqref{eq:Mh_num} and \eqref{eq:Mht_num}, for SM spin $a$ (rows) and DM spin $b$ (columns). Here
$\tau=-t(s+t)$.}
\begin{ruledtabular}
\begin{tabular}{c|ccc|ccc}
 & \multicolumn{3}{c|}{$\mathcal N_h^{ab}$} & \multicolumn{3}{c}{$\mathcal N_{\tilde h}^{ab}$}\\
$a\backslash b$ & $0$ & $\tfrac12$ & $1$ & $0$ & $\tfrac12$ & $1$\\
\hline
$0$ & $\dfrac{\tau^2}{16}$ & $\dfrac{\tau(s^2-4\tau)}{32}$ & $\dfrac{3\tau^2}{16}$
    & $\dfrac{(s^2-6\tau)^2}{36}$ & $\dfrac{\tau(s^2-4\tau)}{2}$ & $\dfrac{s^4-12s^2\tau+108\tau^2}{36}$\\[2ex]
$\tfrac12$ & $\dfrac{\tau(s^2-4\tau)}{32}$ & $\dfrac{s^4-10s^2\tau+32\tau^2}{128}$ & $\dfrac{\tau(5s^2-12\tau)}{32}$
    & $\dfrac{\tau(s^2-4\tau)}{2}$ & $\dfrac{s^4-10s^2\tau+32\tau^2}{8}$ & $\dfrac{\tau(5s^2-12\tau)}{2}$\\[2ex]
$1$ & $\dfrac{\tau^2}{8}$ & $\dfrac{\tau(s^2-2\tau)}{8}$ & $\dfrac{(s^2-\tau)(s^2-3\tau)}{8}$
    & $2\tau^2$ & $2\tau(s^2-2\tau)$ & $2(s^2-\tau)(s^2-3\tau)$\\
\end{tabular}
\end{ruledtabular}
\end{table*}

\subsection{Production rates}
Summing over the SM species with the weights $N_iS_i=(2,45,6)$ for scalars, Weyl fermions and vectors gives
$\bar a_b=\sum_iN_iS_ia_i$ and $\bar c_b=\sum_iN_iS_ic_i$:
\begin{align}
  (\bar a_0,\bar a_{1/2},\bar a_1)=\Big(\tfrac{73}{480},\tfrac{209}{480},\tfrac{303}{160}\Big),\\
  (\bar c_0,\bar c_{1/2},\bar c_1)=\Big(\tfrac{209}{90},\tfrac{209}{30},\tfrac{2717}{90}\Big).
\end{align}
Inserting $\mathcal A=\bar a_b s^2/M_P^4$ and $\bar c_b\,s^4/\{\Lambda^4[\dots]\}$ into the massless-initial-state rate of
Appendix~\ref{app:boltzmann}, with Maxwell--Boltzmann statistics, gives for scalar or vector DM
\begin{align}
  \mathcal R_{h}&=\frac{3\,\bar a_b}{4\pi^5}\,\frac{T^8}{M_P^4},\\
  \mathcal R_{\tilde h}\Big|_{m_{\tilde h}\ll T}&=\frac{3\,\bar c_b}{4\pi^5}\,g_{\rm SM}^2g_{\rm DM}^2\,\frac{T^8}{\Lambda^4},\\
  \mathcal R_{\tilde h}\Big|_{m_{\tilde h}\sim T}&=\frac{\bar c_b}{1024\pi^4}\,g_{\rm SM}^2g_{\rm DM}^2\,
  \frac{m_{\tilde h}^8\,T}{\Lambda^4\,\Gamma_{\tilde h}}\,K_1\!\Big(\frac{m_{\tilde h}}{T}\Big),\\
  \mathcal R_{\tilde h}\Big|_{m_{\tilde h}\gg T}&=\frac{2880\,\bar c_b}{\pi^5}\,g_{\rm SM}^2g_{\rm DM}^2\,
  \frac{T^{12}}{\Lambda^4m_{\tilde h}^4}.
\end{align}
The third line uses the narrow-width approximation. For scalar DM the numerical coefficients are
$73/(640\pi^5)$, $209/(120\pi^5)$, $209/(92160\pi^4)$ and $6688/\pi^5$, respectively.

\bibliographystyle{apsrev4-2}
\bibliography{paper}

\end{document}